\documentclass[prx,preprint,showpacs,preprintnumbers,amsmath,amssymb,floatfix,dvipdfmx]{revtex4-1}
\usepackage{graphicx}

\usepackage{bm}% bold math
\usepackage{xcolor}
\usepackage{url}
\usepackage{bookmark}
\usepackage{lineno}
\newcommand{\be}{\begin{equation}}
\newcommand{\ee}{\end{equation}}
\newcommand{\eq}[1]{Eq.~(\ref{#1})}
\newcommand{\fig}[1]{Fig.~\ref{#1}}
\def\bea{\begin{eqnarray}}
\def\eea{\end{eqnarray}}

\def\vp{{\bf p}}

\begin{document}

\title{Real-time x-ray imaging of combustion reaction inside an operating engine}

\author{Hiroyuki Yamase$^{1*}$, Yuki Mizuno$^{2}$, Hiroaki Suzuki$^{3}$, Naruki Tsuji$^{2}$, Takuyo Oguchi$^{2}$, Go Matsubara$^{2}$, Yoshiharu Sakurai$^{2}$}
\affiliation{
{$^1$}Research Center for Materials Nanoarchitectonics (MANA), National Institute for Materials Science (NIMS), Tsukuba 305-0047, Japan\\
{$^2$} Japan Synchrotron Radiation Research Institute (JSARI), Sayo, Hyogo 679-5198, Japan \\
{$^3$} Japan AeroSpace Technology Foundation (JAST), Sendai, Miyagi 980-0811, Japan
}

\date{April 28, 2026}

\begin{abstract}
Direct, operando characterization of combustion reaction inside an operating engine has long remained experimentally inaccessible. Conventional optical diagnostics becomes increasingly challenging  under the high-pressure, mechanically vibrating, and optically opaque conditions inherent in reciprocating engines. Here, we report operando, time- and space-resolved measurements of combustion in a 3.5~cc reciprocating methanol engine equipped with a glow plug under realistic engine operation, using high-energy synchrotron x-ray  Compton scattering. By decomposing the measured Compton profiles into molecular components, we determine that combustion proceeds via a nearly complete single-step reaction. After ignition, a sharp temperature rise occurs, reaching approximately 1300~K within $\sim$ 0.6~ms near the glow plug; ignition delay is about 0.33~ms. Although the combustion chamber is semicircle in shape with 6 mm diameter, we reveal pronounced spatial inhomogeneity in temperature, with differences approaching 450~K, providing direct insight into the microscopic structure of the combustion event. These results demonstrate x-ray Compton scattering as a powerful platform for quantitative, operando combustion diagnostics applicable to next-generation fuels. \\\\
$^{*}$E-mail: YAMASE.Hiroyuki@nims.go.jp
\end{abstract}

\maketitle

\section*{introduction}
The global transition toward a decarbonized society by 2050, as mandated by the Paris Agreement \cite{misc-paris,jiang25}, has placed intensified demands on combustion technology. Although renewable energy sources are central to this transition, they are not projected to fully meet global energy demand by mid-century. Combustion-based power generation therefore remains indispensable---not only as a platform for carbon-neutral fuels such as H$_{2}$, NH$_{3}$, and biofuels, but also as an indispensable energy source for aviation, space propulsion, and emergency backup systems. Realizing further gains in combustion efficiency and emissions reduction requires a fundamental understanding of the underlying process inside operating engines. 

Engine combustion diagnostics has been dominated by optical techniques. Optical diagnostics has become indispensable for investigating spray formation, ignition, flame propagation, and soot formation in internal combustion engines. Such measurements are typically performed using optical engines equipped with transparent windows that provide optical access and laser-based diagnostics \cite{miles14}.
Optical techniques have successfully visualized fuel sprays, combustion luminosity, and temperature distributions by methods such as two-color soot optical pyrometry and thermographic phosphors \cite{musculus08,solid11,alden11,royo12,reggeti19}.

Despite their success, optical engines cannot faithfully reproduce practical operating conditions because the optical components have limited thermal and mechanical durability. Consequently, measurements are generally restricted to low- or moderate-load operation and rotational speeds well below those of production engines. In addition, optical windows require continuous cleaning from soot deposition, and most optical techniques rely on emitted or scattered light, limiting their applicability in optically dense combustion environments.

Two-color soot optical pyrometry infers gas temperature from the thermal radiation emitted by incandescent soot particles \cite{musculus08,reggeti19} and therefore requires sufficient soot luminosity together with assumptions regarding soot emissivity and radiative properties.

Likewise, laser interferometric holography \cite{tieng92,xiao00,zhao12} provides quantitative density measurements under controlled laboratory conditions but is highly susceptible to mechanical vibration and therefore difficult to implement in sealed, reciprocating engines.

Synchrotron x-ray techniques have been applied to radiography, phase-contrast imaging, x-ray fluorescence spectroscopy, and small-angle x-ray scattering to investigate fuel sprays and multiphase flows inside engines \cite{kastengren14}. X-ray phase-contrast imaging has visualized liquid sprays inside gas turbine swirlers under realistic geometries \cite{sforzo19}. Neutron diffraction has also been employed to monitor transient lattice strain during engine operation \cite{wissink20}.

Nevertheless, a substantial gap remains between laboratory combustion diagnostics and operando characterization of practical engines. Existing synchrotron techniques primarily probe fluid dynamics or structural responses rather than the combustion chemistry itself, whereas optical methods require optical access and are restricted by severe experimental constraints.

High-energy synchrotron x-ray Compton scattering offers a fundamentally different approach \cite{cooper}. Because Compton scattering measures the electron-momentum distribution, it directly reflects changes in the molecular electronic states accompanying chemical reactions. Unlike optical techniques, it requires no optical windows and is applicable under optically opaque conditions. Unlike two-color pyrometry, the temperature is not inferred from emitted radiance but from the Compton scattering intensity and pressure, making the measurement independent of flame luminosity.

Compton scattering has already been demonstrated as a reliable thermometric tool for laminar flames under well-controlled laboratory conditions \cite{sakurai16,sakurai21}. Extending this concept to practical engines provides an opportunity to probe combustion chemistry and temperature simultaneously under realistic operating conditions. In fact, Compton scattering enables direct probing of the electronic states associated with combustion chemistry, thereby bridging the long-standing gap between laboratory combustion diagnostics and operando characterization of practical internal combustion engines.

Here, we demonstrate that high-energy x-ray Compton scattering—which probes the electronic structure of gas-phase molecules—provides a powerful and general approach to studying combustion on a quantum-mechanical basis. The high penetrating power of x-rays at energies allows them to traverse the combustion chamber walls and scatter from electrons of the enclosed gas-phase molecules. The resulting scattered signal encodes a molecule-specific fingerprint known as the Compton profile, which was successfully obtained as reported in Ref.~\cite{mizuno26}. However, they did not analyze Compton profile quantitatively, a possible chemical reaction, nor  temporal and spacial distribution of temperature in the internal combustion engine. 

In this paper, we extract those key information through careful analyses of Compton profile. We decomposed the Compton profile to yield the relative densities of molecular species inside the chamber. Combined with pressure measurements and the ideal gas equation of state, this approach enables determination of molecular composition, its density, and temperature—quantities that are jointly essential for characterizing and optimizing combustion reaction. We present time- and space-resolved Compton scattering measurements inside an operating reciprocating engine, revealing transient ignition phenomena inaccessible to any existing diagnostic technique.
 
\section*{Results}
\subsection*{Compton scattering diagnostics}
Compton scattering describes the inelastic x-ray scattering by electrons in matter, accompanied by a shift of the scattered x-ray wavelength toward longer values \cite{cooper}. Because the Compton profiles of individual molecules can be known a priori from quantum-chemical calculations, the measured profile from a gas mixture can be decomposed into molecular contributions, providing a direct, quantitative measure of chemical composition. The high penetrating power of x-rays allows them to traverse the combustion chamber without significant attenuation, enabling genuine operando measurements under realistic engine conditions. 

\begin{figure}[htb]
\centering
\includegraphics[width=0.8\textwidth]{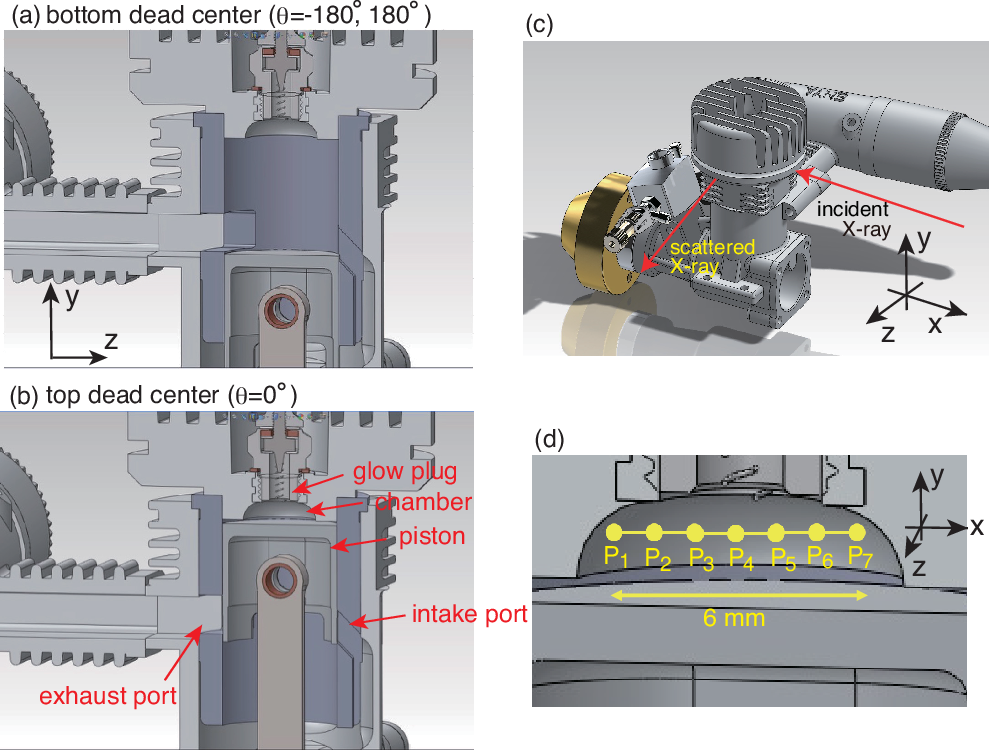}
\caption{{\bf Experimental setup.} ({\bf a,b}) The piston position is defined by the crank angle $\theta$. The piston is located at the bottom dead center at $\theta = \pm 180^{\circ}$ in ({\bf a}), and at the top dead center at $\theta = 0^{\circ}$ in ({\bf b}). 
({\bf c}) The incident x-ray beam is injected into the combustion chamber along the $x$ direction, and x-rays scattered at $90^{\circ}$ are detected.
({\bf d}) Measurements are performed at seven positions with a spacing of 1 mm by translating the combustion chamber along the $x$ axis, while the detector position is kept fixed. (a)-(d) are drawn by Ken Enya \cite{misc-enya}. 
}
\label{model-engine}
\end{figure}

The time-resolved Compton scattering imaging experiment was carried out at the high energy inelastic scattering beamline BL08W at SPring-8, providing incident x-rays with an energy of 115.6~keV. Our reciprocating model engine  is shown in \fig{model-engine}. The engine is a two-cycle design with displacement of 3.5~cc (ENYA 21CX)  \cite{misc-enya} and was made from aluminum. The rotational speed was set to approximately 9000~rpm to ensure stable operation. The incident x-ray beam enters the combustion chamber, and the scattered x-rays at a scattering angle of 90$^{\circ}$ are detected using three Ge solid-state detectors. As illustrated in \fig{model-engine}(d), the combustion chamber is magnified, and measurements were carried out at seven spatial positions, P$_{1}$--P$_{7}$, equally spaced within the chamber. A glow plug is positioned above position P$_{4}$.

%%%%%%%%%%%%%%%%%%%%% FIG. 1 %%%%%%%%%%%%%%%%%%%%%%%%
%%%%%%%%%%%%%%%%%%%%%%%%%%%%%%%%%%%%%%%%%%%%%%%%%

We parameterize the piston position using the crank angle $\theta$, which varies from $-180^{\circ}$ to $180^{\circ}$. The interval $-180^{\circ} \leq \theta \leq 0^{\circ}$ ($0^{\circ} \leq \theta \leq 180^{\circ}$) corresponds to the compression (expansion) process. The crank angles $\theta = 0^{\circ}$ and $\theta = \pm180^{\circ}$ define the top and bottom dead centers, where the piston position is maximized and minimized, respectively; see \fig{model-engine}(a) and (b). The crank angle was discretized into 40 values, namely $\theta = -175.5^{\circ}, -166.5^{\circ}, \ldots, -4.5^{\circ}, 4.5^{\circ}, \ldots, 166.5^{\circ}, 175.5^{\circ}$. The total acquisition time was 60 minutes, corresponding to 1.5 minutes of measurement at each crank angle. 
The crank angle is recorded by a non-contact rotational speed sensor (OH182/E), which generates signals when the piston reaches the  top dead center and the bottom dead center along with the acquisition times. This time-resolved technique are explained in more detail in Ref.~\cite{mizuno26}.

\begin{figure}[tb]
\centering
\includegraphics[width=0.4\textwidth]{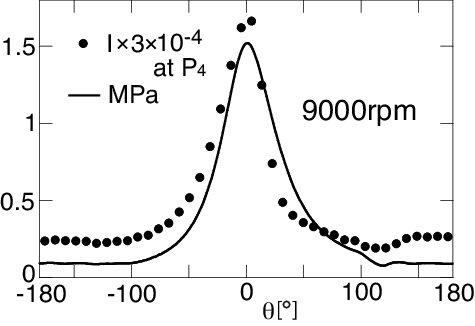}
\caption{{\bf Compton scattering intensity at position P\boldmath{$_{4}$} and internal pressure.} 
The Compton scattering intensity (scaled by a factor of $3 \times 10^{-4}$) and the internal pressure are shown as functions of the crank angle $\theta$. The engine operates at a rotational speed of approximately 9000~rpm.
}
\label{intensP4}
\end{figure}

Figure~\ref{intensP4} shows the obtained Compton scattering intensity at position P$_{4}$ (data at other positions are presented in the Supplementary Information~IV) as a function of the crank angle. The Compton scattering intensity is proportional to the number of electrons within the probed volume, which is $1\mathrm{mm} \times 1\mathrm{mm} \times 1\mathrm{mm}$ in the present experiment. As a result, the intensity exhibits a single pronounced maximum at $\theta = 0^{\circ}$, where the molecular density inside the chamber is highest. Details of the pressure measurements are given in Methods section. 

\begin{figure}[tb]
\centering
\includegraphics[width=0.8\textwidth]{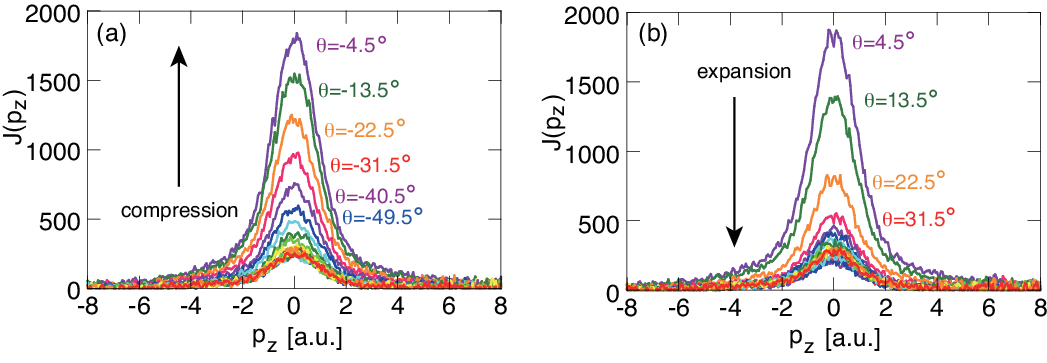}
\caption{{\bf Compton profiles at position P\boldmath{$_{4}$} during compression and expansion.}  
({\bf a}) Compton profiles measured at position P$_{4}$ for 20 crank angles from $-175.5^{\circ}$ to $-4.5^{\circ}$, at intervals of $9^{\circ}$, during the compression process.
({\bf b}) Compton profiles measured at position P$_{4}$ for 20 crank angles from $4.5^{\circ}$ to $175.5^{\circ}$, at intervals of $9^{\circ}$, during the expansion process.
}
\label{CP-P4}
\end{figure}

The corresponding Compton profiles at P$_{4}$ are shown in \fig{CP-P4} for the compression process [\fig{CP-P4}(a)] and the expansion process [\fig{CP-P4}(b)] as functions of $p_{z}$, the projection of the x-ray momentum transfer onto the $z$ axis (Compton profiles at the other positions are given in Supplementary Information~V). Following the time-resolved techniques \cite{mizuno26}, we obtained the Compton profile at each crank angle. This allows us to identify the chemical reaction and extract  temperature evolution as a function of time, as we shall show below. 
Each molecular species possesses a characteristic Compton profile $J(p_{z})$ (see Supplementary Information~I), which can be calculated from first principles using the {\sc GAMESS} quantum chemistry package \cite{barca20}. We verified the reliability of our calculations by reproducing the known Compton profiles of He \cite{kobayashi12}, Ne \cite{kobayashi12}, and convolved N$_2$ \cite{sakurai11}. By reconstructing the measured Compton profiles as linear superposition of the calculated molecular profiles, we can quantitatively extract the relative abundance of each molecular species inside the combustion chamber.

%%%%%%%%%%%%%%%%%%%%% FIG. 2 %%%%%%%%%%%%%%%%%%%%%%%%
%%%%%%%%%%%%%%%%%%%%%%%%%%%%%%%%%%%%%%%%%%%%%%%%%

%%%%%%%%%%%%%%%%%%%%% FIG. 3 %%%%%%%%%%%%%%%%%%%%%%%%
%%%%%%%%%%%%%%%%%%%%%%%%%%%%%%%%%%%%%%%%%%%%%%%%%

\subsection*{Chemical reaction analysis}
The fuel consists of methanol (CH$_{3}$OH), which contains ricinoleic acid (C$_{18}$H$_{34}$O$_{3}$) as a lubricating oil for the reciprocating engine and is mixed with air. The dominant chemical reaction follows a single-step scheme of the form 
\bea
&(2+x_{1}){\rm CH_{3}OH} + (3+x_{2}){\rm O_{2}} + x_{3} {\rm CO_{2}} + x_{4} {\rm H_{2}O} +x_{5}{\rm N_{2}} + x_{6}{\rm C_{18}H_{34}O_{3}}  \nonumber \\
&\longrightarrow  
 x_{1}{\rm CH_{3}OH} + x_{2}{\rm O_{2}} + (2+x_{3}) {\rm  CO_{2}} + (4+x_{4}){\rm  H_{2}O}+ x_{5}{\rm N_{2}} + x_{6} {\rm C_{18}H_{34}O_{3}}  \,.
 \label{reaction}
\eea
where $x_i$ denotes deviations from stoichiometric coefficients. While the air contains about 1~\% argon, we neglect such a contribution and others in the air.

The methanol fuel contains ${\rm C_{18}H_{34}O_{3}}$ at a level of 10~\%, and the intake air is approximated as a mixture of N$_{2}$ (78~\%) and O$_{2}$ (21~\%). Under these conditions, the coefficients in \eq{reaction} satisfy
\be
x_{5}= \frac{78}{21}(3+x_{2})\;, \quad x_{6}= \frac{1}{9}(2+x_{1}) \,.
\label{x5x6}
\ee
Defining 
\bea
&x_{0}= 5+ \sum_{i=1}^{6}x_{i}  \,, \\
&x_{0}^{'}= 6+ \sum_{i=1}^{6}x_{i} \,,
\eea
the molecular ratios before and after combustion can be written as 
\bea
&r_{1}=\frac{2+x_{1}}{x_{0}} \quad r_{2}=\frac{3+x_{2}}{x_{0}} \quad r_{3}=\frac{x_{3}}{x_{0}} \quad 
r_{4}=\frac{x_{4}}{x_{0}} \quad r_{5}=\frac{x_{5}}{x_{0}} \quad r_{6}=\frac{x_{6}}{x_{0}} \,, \label{r0}\\
&r_{1}^{'}=\frac{x_{1}}{x_{0}^{'}} \quad r_{2}^{'}=\frac{x_{2}}{x_{0}^{'}} \quad r_{3}^{'}=\frac{2+x_{3}}{x_{0}^{'}} \quad r_{4}^{'}=\frac{4+x_{4}}{x_{0}^{'}} \quad r_{5}^{'}=\frac{x_{5}}{x_{0}^{'}} \quad r_{6}^{'}=\frac{x_{6}}{x_{0}^{'}}  \label{r1} \,.
\eea
This formulation allows for the possibility that a fraction of each molecular species remains unreacted during combustion.

\begin{table}
\begin{center}
\begin{tabular}{c||c|c}
\hline
molecule & times & probability \\
\hline
CH$_{3}$OH & 55 & 100 \% \\
O$_{2}$  &53 & 96.4 \% \\
CO$_{2}$ &53 & 96.4 \% \\
H$_{2}$O  &53 & 96.4 \% \\
\hline
\end{tabular} 
\end {center}
\caption{{\bf Probability to find solutions with \boldmath{$x_{i} < 0.1$}.} Compton profile is decomposed by nonlinear programing approach at the crank angle $\theta= -94.5^{\circ}, -85.5^{\circ}, \dotsm  -13.5^{\circ}$, and $-4.5^{\circ}$ with the width $9^{\circ}$---in total at 11 crank angles. The objective function 
Eq.~(S7) is optimized for 80 different initial values chosen at  random and 5 best solutions are taken at each crank angle---in total we obtain 55 solutions. Then the total number of solutions with $x_{i} < 0.1$ are counted and its probability is shown in the right column. 
}
\label{table}
\end{table}

\begin{figure}[tb]
\centering
\includegraphics[width=0.8\textwidth]{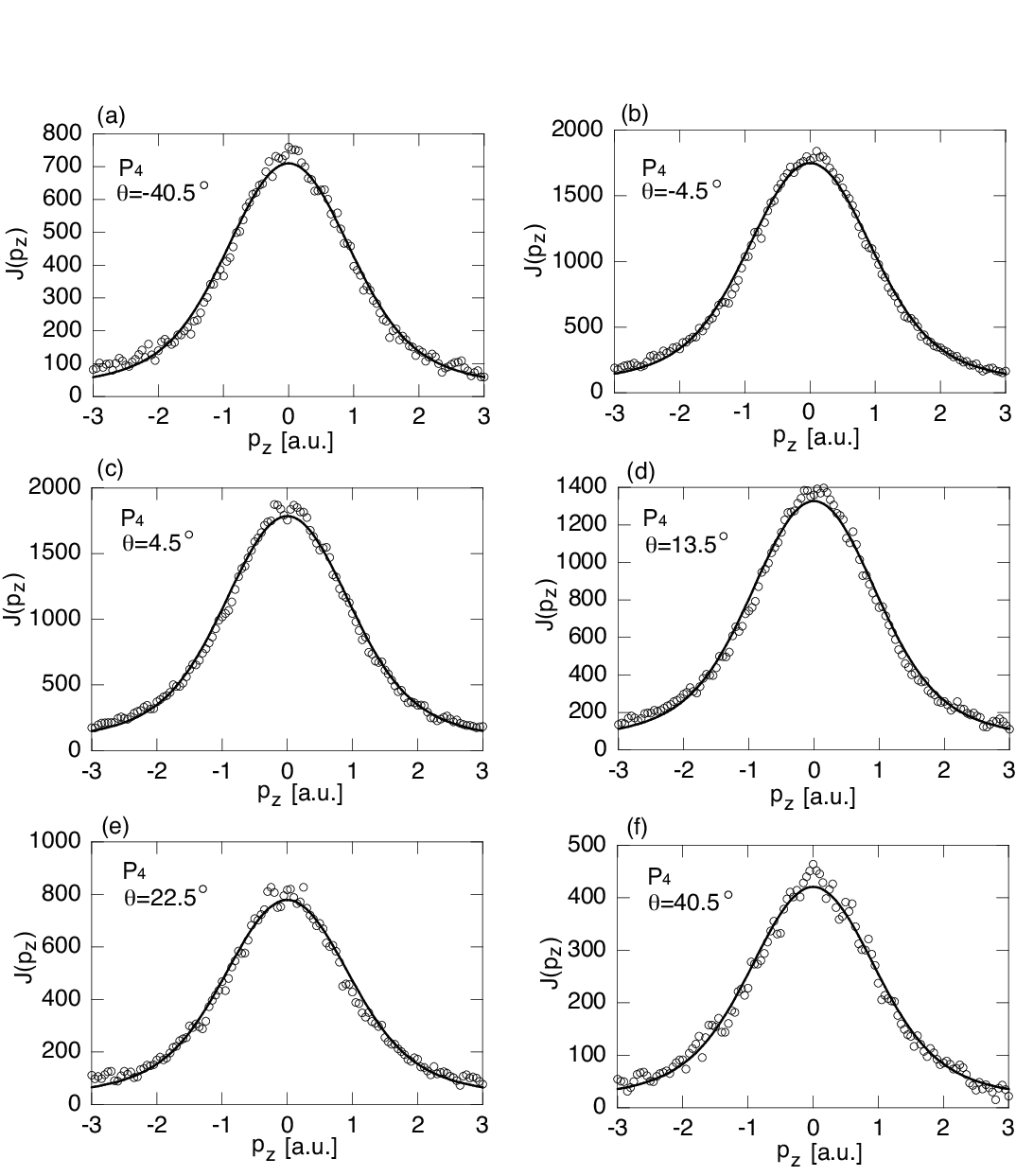}
\caption{{\bf Resulting fit of Compton profile at P$_{4}$.} 
Fits (solid curves) to the experimentally observed Compton profiles (open symbols) for representative crank angles  ({\bf a}) $\theta=-40.5^{\circ}$,  ({\bf b}) $\theta=-4.5^{\circ}$,  ({\bf c}) $\theta=4.5^{\circ}$,  ({\bf d}) $\theta=13.5^{\circ}$,  ({\bf e}) $\theta=22.5^{\circ}$,  and ({\bf f}) $\theta=40.5^{\circ}$, obtained using \eq{reaction} with the solution given by \eq{reaction-ans}. 
}
\label{fit-main}
\end{figure}

The Compton profile of each molecule is provided in the Supplementary Information~I, and its temperature dependence is negligible for the present analysis. Indeed, even for a large molecule such as ${\rm C_{18}H_{34}O_{3}}$, the energy separation between the lowest unoccupied and highest occupied molecular orbitals corresponds to a temperature scale of approximately $7.9\times 10^{4}$~K. We therefore employ the Compton profile of each molecule at zero temperature and fit the experimentally observed Compton profiles using a nonlinear programming approach. Fitted results are summarized in Table \ref{table}; Details of the fitting procedure are described in the Supplementary Information~II. The best-fit solution yields
\be
x_{1}=x_{2}=x_{3}=x_{4} \approx 0 \,,
\label{reaction-ans}
\ee
which indicates that the combustion proceeds essentially to completion. The fitted results are shown in \fig{fit-main}---the quality of fitting is very good. 
%%%%%%%%%%%%%%%%%%%%% FIG. 4 %%%%%%%%%%%%%%%%%%%%%%%%
%%%%%%%%%%%%%%%%%%%%%%%%%%%%%%%%%%%%%%%%%%%%%%%%%

The resulting chemical reaction is therefore given by 
\bea
&2{\rm CH_{3}OH} + 3{\rm O_{2}} + \frac{78}{7} {\rm N_{2}} + \frac{2}{9} {\rm C_{18}H_{34}O_{3}} \nonumber \\
&\longrightarrow 2{\rm CO_{2}} + 4{\rm H_{2}O} + \frac{78}{7} {\rm N_{2}} + \frac{2}{9} {\rm C_{18}H_{34}O_{3}} \,,
\label{reaction2}
\eea
where the coefficients $\frac{78}{7}$ and $\frac{2}{9}$ follow directly from substituting $x_{1}=x_{2}=0$ into the constraints of \eq{x5x6}. The observed stable operation of the engine at high rotational speed (9000~rpm) is consistent with nearly complete combustion. As  a result, we can conclude that the air-fuel ratio is about 6.4, i.e., theoretical air-fuel ratio.   

Although the measurements reveal clear signatures of an ignition delay (discussed in detail below), a full treatment of the time-dependent radical generation---involving dozens of intermediate species and reaction pathways---lies beyond the scope of the present work. We therefore adopt the global reaction in \eq{reaction2}  as a leading-order description of the combustion process. This single-step approximation is well-supported by the data during both compression and post-combustion expansion phases, where the measured Compton profiles are well reproduced by the complete-combustion solution of \eq{reaction-ans}; see also \fig{fit-main}. The validity and limitations of this approximation are discussed quantitatively in Supplementary Information~II and III.

\subsection*{Temperature response} 
The Compton scattering intensity $I$ is proportional to the electron density within the probed volume ($1\times 1 \times 1$ mm$^{3}$) and is expressed as
\be
I = C \left(   \sum_{j=1}^{M} n_{ej}r_{j}  \right) \rho \,,
\label{compton-intensity}
\ee
where $j$ labels the molecular species in the gas mixture and $M$ is the number of distinct molecules. Here $n_{ej}$ denotes the number of electrons in molecule $j$, $r_{j}$ is its molecular ratio, and $\rho$ is the  total molecular density; the molecular density of each species is therefore $\rho_{j}=\rho r_{j}$. Microscopically, the prefactor $C$ is given by the product of the incident photon flux, the incident and scattered x-ray transmittances, the effective probing volume, and the Klein-Nishina differential cross section \cite{cooper}. Importantly, this factor is independent of molecular species and can thus be treated as a constant.

Introducing a reference point characterized by temperature $T_{0}$, pressure $P_{0}$, Compton intensity $I_{0}$, and the molecular density $\rho_{0}$, the constant $C$ can be written as
\be
C=\frac{I_{0}}{n_{r}\rho_{0}} \,,
\label{constant}
\ee
where $n_{r}= \sum_{j=1}^{M} n_{ej} r_{j}=16.919$ from Eqs.~(\ref{r0}) and (\ref{reaction-ans}). The molecular density depends on the crank angle $\theta$ and is given by
\be
\rho(\theta) =\sum_{j=1}^{M}\rho_{j} = \frac{I(\theta)}{C n_{r}} = \frac{I(\theta)}{I_{0}}\rho_{0}  
 \quad {\rm for \; \theta  < 0^{\circ}} \,,
\ee
with $I(\theta)$ denoting the Compton scattering intensity measured at crank angle $\theta$.

Let $T(\theta)$ and $P(\theta)$ (see \fig{intensP4}) be the temperature and pressure at crank angle $\theta$. The gas equation of state then yields
\be
T(\theta)=\frac{P(\theta) 10^{-6}}{k_{B} \rho(\theta)} = \frac{P(\theta)}{P_{0}} \frac{\rho_{0}}{\rho(\theta)}T_{0 }= \frac{P(\theta)}{P_{0}} \frac{I_{0}}{I(\theta)} T_{0} \quad {\rm for \; \theta  < 0^{\circ}} \, ,
\label{T-before}
\ee
where the pressure is measured in units of MPa and $k_{B}$ is the Boltzmann constant. After combustion, the molecular composition changes, leading to $n_{r}^{'} = \sum_{j=1}^{M'} n_{ej} r_{j}^{'}=15.945$ [see Eqs.~(\ref{r1}) and (\ref{reaction-ans})]. Accounting for this effect, the molecular density is modified as 
\be
\rho(\theta) =\sum_{j=1}^{M}\rho_{j} = \frac{I(\theta)}{C n_{r}} = \frac{I(\theta)}{I_{0}}\rho_{0}  \frac{n_{r}}{n_{r}^{'}}
 \quad {\rm for \; \theta  > 0^{\circ}} \,.
\ee
Therefore the temperature is given by
\be
T(\theta)= \frac{P(\theta)}{P_{0}} \frac{I_{0}}{I(\theta)} T_{0} \frac{n_{r}^{'}}{n_{r}} \quad {\rm for \; \theta > 0^{\circ}}\,.
\label{T-after}
\ee
Equations~(\ref{T-before}) and (\ref{T-after}) demonstrate that relative temperature variations can be determined even in the absence of absolute reference data. In practice, however, reference measurements are typically available, allowing the absolute temperature inside the combustion chamber to be quantitatively extracted.

%%%%%%%%%%%%%%%%%%%%% FIG. 5 %%%%%%%%%%%%%%%%%%%%%%%%
\begin{figure}[th]
\centering
\includegraphics[width=0.5\textwidth]{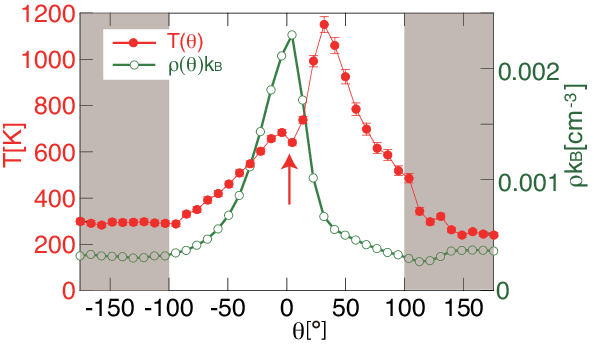}
\caption{{\bf Temperature and molecular density evolution at position P$_{4}$ as a function of crank angle \boldmath{$\theta$}.} 
The temperature drop indicated by arrow could be an artifact of the present model (see the main text).  
The intake-port closing, exhaust-port closing, exhaust-port opening, and intake-port opening occur at crank angles of -110$^{\circ}$, -100$^{\circ}$, 100$^{\circ}$, and 110$^{\circ}$, respectively;  Fuel delivery happens  when the intake port opens (at $\theta= 110^{\circ}$)---thus the present analysis is not applicable in $| \theta | >100^{\circ}$ as shown by the grey-shaded regions. The engine uses a preheated glow plug for ignition, and no spark plug is used [\fig{model-engine}(b)]. Hence no spark-plug trigger timing is indicated in the figure. The error bars of the molecular density $\rho$ is about the size of the circle symbols in the entire region.  
}
\label{P4-temp}
\end{figure}
%%%%%%%%%%%%%%%%%%%%%%%%%%%%%%%%%%%%%%%%%%%%%%%%%
The reference data are taken at $\theta=-175.5^{\circ}$ (near the bottom dead center), where the temperature and pressure are $T_{0}\approx300$~K and $P_{0}=0.094$~MPa, respectively, by assuming that those data may not change much up to $\theta = -100^{\circ}$. This assumption is supported by the near-constant Compton scattering intensity and pressure observed over this crank-angle interval (\fig{intensP4}). Using these reference values, the temperature and the molecular density at the central position P$_4$ are calculated and shown in \fig{P4-temp}. Near the top dead center ($\theta=-4.5^{\circ}$), the temperature reaches approximately 700~K and ignition is triggered by the glow plug.

Immediately following ignition, a transient temperature decrease of approximately 40~K is observed. This could  be an artifact of the present model where \eq{T-after} changes discontinuously  by the fact $n_{r}^{'}/n_{r}=0.942 (<1)$, although we cannot exclude a possibility that  gas temperature actually drop in the same order;  see Supplementary Information III.

On the other hand,  a sharp increase of temperature after ignition is due to formation of radical pool, namely chemical induction, before reaching the final composition in \eq{reaction2}. This process is accompanied by 
exothermic oxidation, reaching approximately 1200~K at position P$_{4}$ within $\sim$ 0.6~ms ($\theta=31.5^{\circ}$). The attainment of maximum temperature marks the effective completion of combustion. The entire sequence is captured with millisecond temporal resolution by the Compton scattering measurements.  

Over the same crank-angle range, the molecular density varies from approximately $0.3\times10^{-3}$ to $2.5\times10^{-3}/k_{B}$~cm$^{-3}$, corresponding to a gas compression ratio of about 8. Notably, although the temperature increases in $4.5^{\circ} \leq \theta \leq 31.5^{\circ}$, the molecular density decreases rapidly owing to the reciprocating motion of the piston as shown in \fig{P4-temp}.

\subsection*{Spatial inhomogeneity}  
\begin{figure}[t]
\centering
\includegraphics[width=0.6\textwidth]{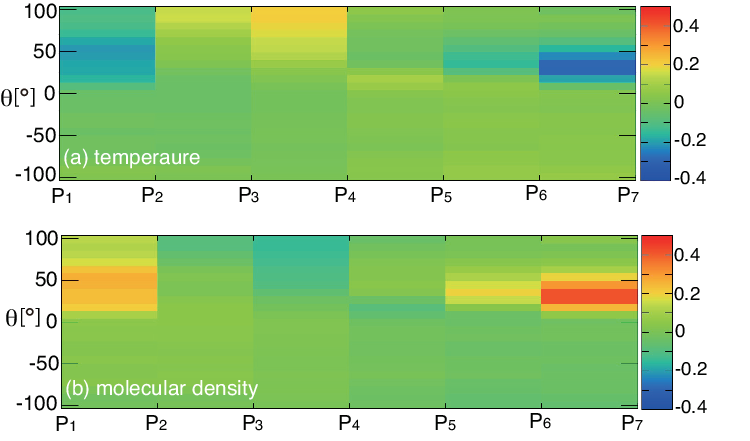}
\caption{{\bf Spatial inhomogeneity of temperature and molecular density inside the combustion chamber.} 
({\bf a}) Relative temperature distribution with respect to position P$_{4}$, defined as $\delta T(\theta)_{i}=(T(\theta)|_{P_{i}} - T(\theta)|_{P_{4}}) /  T(\theta)|_{P_{4}}$. 
({\bf b}) Relative molecular density distribution with respect to position P$_{4}$, defined as $\delta \rho(\theta)_{i}=(\rho(\theta)|_{P_{i}} - \rho(\theta)|_{P_{4}}) /  \rho(\theta)|_{P_{4}}$. 
}
\label{map-temp}
\end{figure}

Measurements at the remaining positions, P$_1$, P$_2$, P$_3$, P$_5$, P$_6$, and P$_7$, reveal a pronounced spatial inhomogeneity in both temperature and molecular density within the combustion chamber. To visualize these variations, we plot the relative temperature deviation 
\be
\delta T(\theta)_{i}=\frac{T(\theta)|_{P_{i}} - T(\theta)|_{P_{4}}}{T(\theta)|_{P_{4}}}
\ee
and the relative molecular density deviation
\be
 \delta \rho(\theta)_{i}=\frac{\rho(\theta)|_{P_{i}} - \rho(\theta)|_{P_{4}}}{\rho(\theta)|_{P_{4}}}
 \ee
in \fig{map-temp}(a) and \ref{map-temp}(b), respectively. The distributions evolve markedly between the compression phase ($\theta < 0^{\circ}$) and the expansion phase ($\theta > 0^{\circ}$). During compression, the temperature at positions $P_{i}<P_{4}$ is systematically lower than at $P_{i}>P_{4}$. During expansion, by contrast, the temperatures at $P_{1}$, $P_{6}$, and $P_{7}$ are reduced relative to the other positions. Owing to the gas dynamics, regions of lower temperature correspondingly exhibit higher molecular density under the constant pressure condition.

%%%%%%%%%%%%%%%%%%%%% FIG. 6 %%%%%%%%%%%%%%%%%%%%%%%%
%%%%%%%%%%%%%%%%%%%%%%%%%%%%%%%%%%%%%%%%%%%%%%%%%

%%%%%%%%%%%%%%%%%%%%% FIG. 7 %%%%%%%%%%%%%%%%%%%%%%%%
\begin{figure}[h]
\centering
\includegraphics[width=0.5\textwidth]{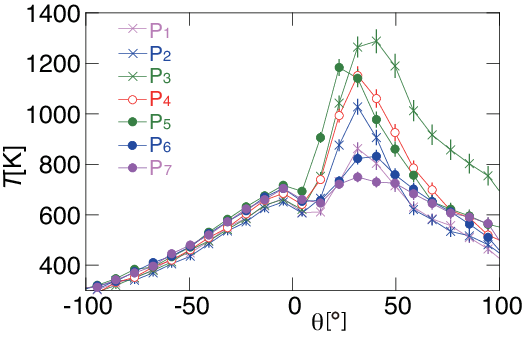}
\caption{{\bf Temperature evolution during a combustion cycle at all measured positions as a function of the crank angle \boldmath{$\theta$}.}  %({\bf b}) Magnified view around $\theta = 0^{\circ}$, highlighting the transient temperature suppression immediately following ignition. 
Vertical bars represent error ones. 
} 
\label{all-temp}
\end{figure}
%%%%%%%%%%%%%%%%%%%%%%%%%%%%%%%%%%%%%%%%%%%%%%%%%

To analyze the temperature distribution more quantitatively, \fig{all-temp} shows the temperature evolution at all measured positions. At $\theta=-4.5^{\circ}$, just before ignition trigger, the temperature inside the combustion chamber is already inhomogeneous, with a maximum of approximately 717~K at P$_5$ and a minimum of about 651~K at P$_2$, yielding a temperature difference of 66~K. The ideal symmetry about P$_4$ is broken, likely because the tip direction of the glow plug is not exactly at the top of position  P$_{4}$.

The maximum temperature achieved after ignition varies significantly across the chamber, ranging from approximately 1150~K to 1300~K at the central positions P$_{2}$--P$_{5}$, while the peripheral positions P$_1$, P$_6$, and P$_7$  reach at most $\sim$ 850~K (\fig{all-temp}). The pronounced temperature gradient---with a chamber-wide difference approaching 450~K across a lateral span of only 6~mm---is remarkable and underscores the highly inhomogeneous nature of the combustion process even in a small-displacement engine. Notably, position P$_3$, which exhibits a relatively low temperature just prior to ignition ($\theta =-4.5^{\circ}$), eventually reaches the highest temperature in the chamber at $\theta=40.5^{\circ}$ ($\sim$ 0.75~ms after ignition). 

Such strong spatial inhomogeneity in temperature, while seemingly detrimental, may play a protective role in engine operation: by concentrating the highest temperatures near the ignition source in sub-millisecond order, the chamber walls and peripheral regions are protected from extreme thermal stress. This is important to prevent the combustion chamber from melting.

\subsection*{Ignition delay}  
Finally, we examine the ignition delay, which is a critical parameter in combustion engine design and a key determinant of engine knock and efficiency \cite{heywood,zwang17}. The total interval between the top bottom center ($\theta=0^{\circ}$) and the attainment of maximum temperature spans approximately 0.33--0.67~ms across the seven measurement positions. However, this interval conflates two physically distinct processes---radical chain-branching (the ignition delay) and the subsequent heat-release phase (the combustion time)---and should not be identified with the combustion time alone.

%%%%%%%%%%%%%%%%%%%%% FIG. 8 %%%%%%%%%%%%%%%%%%%%%%%%
\begin{figure}[t]
\centering
\includegraphics[width=0.5\textwidth]{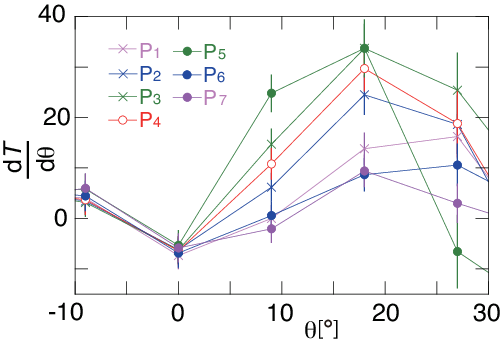}
\caption{{\bf Rate of temperature change during ignition and combustion.}
First derivative of the temperature with respect to the crank angle, ${\rm d}T/{\rm d}\theta$, plotted as a function of $\theta$ at all measured positions. Vertical bars represent error ones. 
}
\label{dT}
\end{figure}
%%%%%%%%%%%%%%%%%%%%%%%%%%%%%%%%%%%%%%%%%%%%%%%%%

To isolate the ignition delay, we examine the rate of temperature rise, ${\rm d}T/{\rm d}\theta$, shown in \fig{dT}. The ignition delay is defined as the interval from the top dead center to the point of maximum temperature rise rate. The maximum of ${\rm d}T/{\rm d}\theta$  occurs at $\theta\approx 18^{\circ}$, corresponding to an ignition delay of approximately 0.33~ms. This value is in quantitative agreement with shock-tube measurements and kinetic model predictions for methanol oxidation at comparable temperatures (750--1300~K) and pressures \cite{bowman75,li07}, providing external validation of the Compton scattering thermometry approach.

The remaining interval---from the maximum of ${\rm d}T/{\rm d}\theta$ to the temperature peak---spans approximately 0--0.34~ms and can be interpreted as the combustion time, i.e., the duration over which the bulk of heat release occurs. This remarkably short combustion time implies that, once ignition is established, the exothermic reactions proceed quasi-instantaneously at each position. Given the typical laminar burning velocity of methanol ($\sim$ 0.3--0.5~m\,s$^{-1}$; Refs.~\cite{vancoillie12,mitu15}), flame propagation across the 6-mm chamber would require approximately 12--20~ms---far longer than the observed combustion time. This analysis therefore suggests that the flame does not travel from P$_{4}$ across the chamber, but instead initiates nearly simultaneously at all seven measurement positions. 
%This conclusion is directly supported by the synchronous temperature decrease observed at all positions at $\theta=0^{\circ}$ in \fig{all-temp}, which is consistent with a spatially distributed ignition event triggered by the diffusion of reactive radicals. 

\section*{Conclusions and discussion}
We have demonstrated the operando, non-destructive x-ray Compton scattering measurements inside an operating reciprocating engine, extracting molecular composition, its density, and temperature with millisecond temporal resolution and millimeter spatial resolution. Methanol combustion in this engine proceeds to near-complete conversion under stable high-speed operation (9000~rpm). An ignition delay of $\sim$ 0.33~ms, consistent with existing kinetic model calculations, is identified from the temperature rise rate. Pronounced spatial inhomogeneity in temperature (up to 450~K across 6~mm) and the molecular density is revealed.

%The central and unexpected discovery is a transient temperature decrease of 25--60 K at the moment of ignition, attributed to the endothermic generation of reactive radical species and dissociation of C-H bonding.   This phenomenon---observable only through a diagnostic capable of accessing the interior of an operating engine with sub-millisecond time resolution---constitutes the first direct experimental evidence of radical-induced thermal quenching at the onset of ignition in a practical engine. An ignition delay of $\sim$ 0.33~ms, consistent with existing kinetic model calculations, is identified from the temperature rise rate. Pronounced spatial inhomogeneity in temperature (up to 450~K across 6~mm) and the molecular density is revealed. 

Looking ahead, several improvements would substantially extend the capabilities demonstrated here. First, exploiting the higher brightness of the upcoming SPring-8-II facility would enable two-dimensional tomographic reconstruction of temperature and density. Second, improving momentum resolution from the current $\Delta p_{z} \sim 1$~a.u. toward $\sim$ 0.57~a.u. (see Supplementary Information~I) would enable direct spectroscopic identification of radical intermediates---a capability that would transform Compton scattering into a fully quantum-mechanically resolved kinetic probe. Third, installation of a rotary encoder improves the accuracy of crank angle. Together, these advances would position the technique for application to next-generation fuels such as H$_{2}$, NH$_{3}$, and others, where operando diagnostics is currently most lacking.

\section*{Methods} 
The fuel of the model engine is supplied when the intake port opens at a crank angle of approximately 110$^{\circ}$. No spark plug is used; instead, a preheated glow plug is employed. The methanol is premixed with air and vaporized upstream before entering the combustion chamber, rather than being injected as a liquid into the cylinder. The methanol-to-air mixing ratio is approximately 1:6.4 by mass (air-fuel ratio of approximately 6.4). In fact, we have confirmed that the  almost complete reaction occurs in our measurements [see Eqs.~(\ref{reaction-ans}) and (\ref{reaction2})].  

The fuel used in the experiment was a custom-made glow fuel manufactured by KLOTZ. It consisted of 90 \% methanol and 10 \% KLOTZ lubricating oil. The exact composition of the lubricating oil is proprietary, but it is similar to C$_{18}$H$_{34}$O$_{3}$.  
The fuel supply system consisted of a 5-L fuel tank connected in series, vertically above, to a 200-cc engine fuel tank. Since the 200-cc tank alone was insufficient for long-duration operation and engine speed became unstable when the fuel level fell below approximately 100 cc, the 200-cc tank was continuously replenished by gravity from the 5-L tank.
The fuel supplied from the 200-cc tank was mixed with air at the carburetor and introduced into the cylinder by the suction generated during the downward motion of the piston. 
The overall operating conditions were maintained under steady-state engine operation at the prescribed operating speed and fuel supply rate.

Our measurement is not a stroboscopic one. Instead, all data were acquired simultaneously during continuous engine operation. The times,  at which the piston reached the top dead center and the bottom dead center, as well as the data acquisition times, were recorded by a digital signal processor. The time intervals from the bottom to the top dead center and from the top to the bottom dead center were each divided into 20 time bins, resulting in a total of 40 time bins per engine cycle. The crank angle corresponding to each time bin was determined from the recorded timing information. The x-ray signals within each time bin were accumulated, and this process was repeated over multiple engine cycles to obtain Compton-scattering x-ray spectra at each crank angle.

The pressure measurements were conducted separately from the Compton scattering. A Kistler in-cylinder pressure sensor (6081A) was installed near the outer wall of the combustion chamber, at a location relatively far from the center of the combustion chamber. The engine speed was measured using a toothed gear and a magnetic gear-speed sensor (FP12-50). The engine speed and in-cylinder pressure were simultaneously acquired using a combustion analysis system (Kistler KiBox, 2893A), and the pressure data were recorded at a crank-angle resolution of 0.1$^{\circ}$.

\acknowledgments
The authors thank Ken Enya for creating the model engine, discussions, and permission to use his drawings. We also thank Ayako Nakata, Toshio Osada, Makoto Osawa, Hiroshi Sakurai, Tadaharu Yokokawa for the data analysis of  combustion processes. The experiments of Compton scattering imaging were performed with the approval of the Japan Synchrotron Radiation Research Institute (JASRI) (Proposal No.~2022A1277, 2022B1176, 2023A1222, 2023B1264). H.Y. acknowledges support from the World Premier International  Research Center Initiative (WPI), MEXT, Japan.

\vspace{10mm}
\noindent{\bf Funding}

This work was  supported by the Acquisition, Technology \& Logistic Agency (ATLA) (Project No.~JPJ004596). 

\vspace{10mm}
\noindent {\bf Author contributions}

H.Y. conceived and initiated the present project and Y.S. organized the experimental group. Y.M., H.S., N.T., T.O., and G.M. performed the Compton scattering experiments.  H.Y. analyzed the data and wrote the manuscript with an input from Y.M., T.O.,  and Y.S.

\vspace{10mm}
\noindent {\bf Competing interests}

The authors declare no competing interests. 

\vspace{10mm}
\noindent {\bf Data availability}

The source data for Figures 2, 3, 4, 5, 6, 7, 8 are in Supplementary Data 1, 2, 3, 4, 5, 6, 7, respectively.   
%All relevant data are available from H.Y. upon reasonable request.

\vspace{10mm}
\noindent {\bf Code availability}

No special codes are used in this study, 

\bibliography{main}

\begin{thebibliography}{10}
\bibitem{misc-oxygen}
\bibinfo{note}{In contrast to the other molecules we considered, O$_{2}$
  exhibits an open shell structure with spin 1. Hence up-spin and down-spin
  components are computed separately in \eq{Jjpz}. Consequently there is no
  factor of 2.}
\end{thebibliography}
%\end{document}

%\end{document}

%\appendix
\newpage
\begin{center}
{\bf \Large Supplementary Information}
\end{center}

\setcounter{section}{0}
\setcounter{figure}{0}
\setcounter{equation}{0}
\newcommand{\eqs}[1]{Supplementary Eq.~(\ref{#1})}
\newcommand{\figs}[1]{Supplementary Fig.~\ref{#1}}

\renewcommand{\thefigure}{S\arabic{figure}}%
\renewcommand{\theequation}{S\arabic{equation}}%

\section{Compton profiles of individual molecules}
Electronic wave functions for each molecular species were computed using the ab initio quantum-chemistry package {\sc GAMESS} \cite{barca20}, employing the B3LYP hybrid density functional together with the 6-31G($d$,$p$) Gaussian basis set. This level of theory provides a reliable and computationally tractable description of valence electron density, which dominates the Compton profile at the momentum transfers relevant to the present experiment.

The Compton profile $J_{j}(p_{z})$ of a molecular species $j$ is defined as 
\be
J_{j}(p_{z}) = 2 \int {\rm d} p_{x} {\rm d} p_{y} \sum_{m}f(E_{jm}) \Psi_{jm}^{*}(\vp) \Psi_{jm}(\vp) \,, 
\label{Jjpz}
\ee
where the factor 2 comes from the spin degrees of freedom \cite{misc-oxygen}; $f(E_{jm})$ is the Fermi-Dirac distribution function;  $\Psi_{jm}(\vp)$ is the Fourier transformed molecular orbital labeled by a quantum state $m$. The profile satisfies the sum rule 
\be
\int J_{j}(p_{z}) {\rm d}p_{z} = n_{ej} \,,
\ee
where $n_{ej}$ denotes the total number of electrons of molecule $j$. 

%%%%%%%%%%%%%%%%%%%%% FIG. 9  S1%%%%%%%%%%%%%%%%%%%%%%%%
\begin{figure}[ht]
\centering
\includegraphics[width=0.8\textwidth]{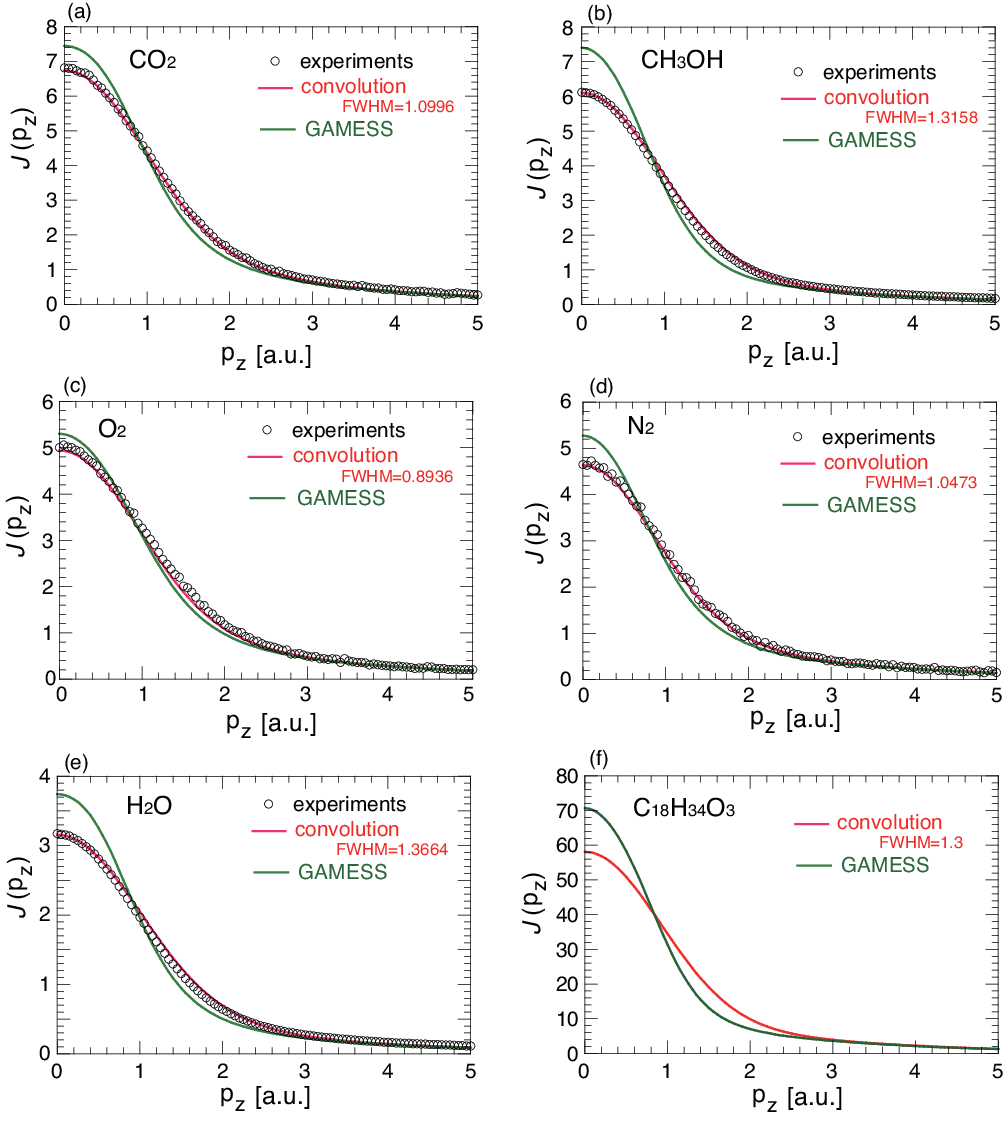}
\caption{{\bf Molecular Compton profiles used for quantitative analysis.} 
Compton profiles of individual molecules: ({\bf a}) CO$_2$, ({\bf b}) CH$_3$OH, ({\bf c}) O$_2$, ({\bf d}) N$_{2}$, ({\bf e}) H$_{2}$O, and ({\bf f}) C$_{18}$H$_{34}$O$_{3}$. Experimental data are shown by open circles, and ab initio results obtained using {\sc GAMESS} are shown by green curves. To reproduce the experimental resolution, the calculated profiles are convolved with a Gaussian function (red curves). No experimental data are available for ({\bf f}), where a full width at half maximum (FWHM) of 1.3~a.u. is assumed.
}
\label{CP-conv}
\end{figure}
%%%%%%%%%%%%%%%%%%%%%%%%%%%%%%%%%%%%%%%%%%%%%%%%%

After taking the spherical average, we obtain the ab initio Compton profiles shown by green curves in \fig{CP-conv}. Although the overall line shapes are well reproduced, systematic deviations from the experimental data $J_{\rm exp}(p_z)$ persist, arising primarily from the finite momentum resolution of the detector system. To account for this instrumental broadening, each theoretical profile  is convolved with a Gaussian point-spread function $g(\tau)$ of width $\sigma$ as 
\bea
&&J_{\rm cov}(p_{z})=\int J_{j}(p_{3}) g (p_{z} -p_{3}) {\rm d} p_{3} \,,  \\
&&g(\tau) =\frac{1}{\sqrt{2 \pi \sigma}} {\rm e}^{-\frac{\tau^{2}}{2\sigma^{2}}} \,, \\
&& \Delta p_{z}= 2 \sigma \sqrt{2 \log 2} \label{width} \,.
\eea
The optimal full-width at half-maximum \eq{width} is determined independently for each molecular species by minimizing the residual sum of squares: 
\be
F(\Delta p_{z}) = \sum_{p_{z}}(J_{\rm exp}(p_{z}) - J_{\rm cov}(p_{z}))^{2}\,. 
\label{fwhm}
\ee
The resulting convolved profiles (red curves in \fig{CP-conv}) reproduce the experimental data with high fidelity, confirming the validity of the ab initio calculations and the reliability of the instrumental resolution correction.

Direct Compton scattering measurements of C$_{18}$H$_{34}$O$_3$ (ricinoleic acid) were not performed. 
%, as this molecule is a viscous liquid at room temperature and its vapor pressure is negligibly small. 
To construct the convolved Compton profile, we adopt the momentum resolution $\Delta p_{z} \approx 1.3$~a.u.  obtained from measurements of the liquid-phase molecules CH$_{3}$OH and H$_{2}$O under identical detector geometry [Figs.~\ref{CP-conv}(b) and (e)]. This is justified because the instrumental resolution is determined by the detector geometry and the incident photon energy, both of which are independent of the molecular species probed.

The momentum resolution achieved in the present experiment, $\Delta p_{z} \sim 1$~a.u., is approximately a factor of two worse than the optimal value of $\sim$ 0.57~a.u. reported for gas-phase Compton scattering at the BL08W beamline under optimized conditions \cite{sakurai11,kobayashi11}. This degradation is a deliberate consequence of the detector geometry: to maximize the detected solid angle and thereby achieve adequate counting statistics within the constrained 60-minute acquisition time, the Ge solid-state detectors were placed in close proximity to the combustion chamber. The resulting large angular acceptance integrates over a wider range of momentum transfers, enhancing signal intensity at the cost of momentum resolution. This trade-off is inherent to operando measurements under realistic engine conditions. Future experiments with a higher-flux x-ray source or an expanded  detector arrays could relax this constraint and approach the resolution required for direct spectroscopic identification of radical species via their Compton profiles.

\section{Determination of molecular ratios in \eq{reaction}}
To extract the molecular ratios $\{r_{j}\}$ from the measured Compton profiles, we formulate the problem as a constrained nonlinear programing optimization. The objective function,  
\be
F(\{r_{j}\},\alpha)= \sum_{p_{z}} \left|  J(p_{z}) - \alpha  \sum_{j}^{M} J_{j}(p_{z}) r_{j}   \right| \,,
\label{fun-objective}
\ee
measures the residual between the observed profile $J(p_{z})$ and a linear superposition of molecular reference profiles $J_{j}(p_{z})$, weighted by the molecular ratios $r_{j}$ and an overall scaling factor $\alpha$. Here, $j$ labels each molecular species participating in the reaction described by \eq{reaction}, and $M$ denotes the total number of molecular species considered. The objective function is subject to three constraints, 
\bea
&&\int J(p_{z}){\rm d}p_{z} = \alpha  \sum_{j}^{M}  r_{j} \int J_{j}(p_{z}){\rm d}p_{z}  \,,\\
&& \sum_{j}^{M} r_{j} =1 \,, \\
&& r_{j} \geq 0 \,. 
\eea
These constraints enforce, respectively, conservation of the total electron number, normalization of the molecular ratios to unity, and physical non-negativity of all $r_{j}$. 

Because experimentally obtained Compton profiles may take small negative values at large momenta ($| p_{z} | >0.3$)  due to statistical uncertainty and background subtraction, the fitting range is restricted to $| p_{z} |  \leq 0.3$.

\subsection{Multi-start optimization strategy}  
A key technical difficulty is the determination of the overall scaling factor $\alpha$ in \eq{fun-objective}. Because the experimental momentum resolution is limited to approximately $\Delta p_{z} \sim 1$~a.u.,  the measured Compton profiles do not possess sufficient accuracy to uniquely fix $\alpha$. In practice, certain molecular profiles $J_{j}(p_{z})$ may be overestimated or underestimated, leading to compensating adjustments among different molecular contributions while still minimizing $F(\{r_{j}\},\alpha)$.

%%%%%%%%%%%%%%%%%%%%% FIG. 10 S2 %%%%%%%%%%%%%%%%%%%%%%%%
\begin{figure}[t]
\centering
\includegraphics[width=0.8\textwidth]{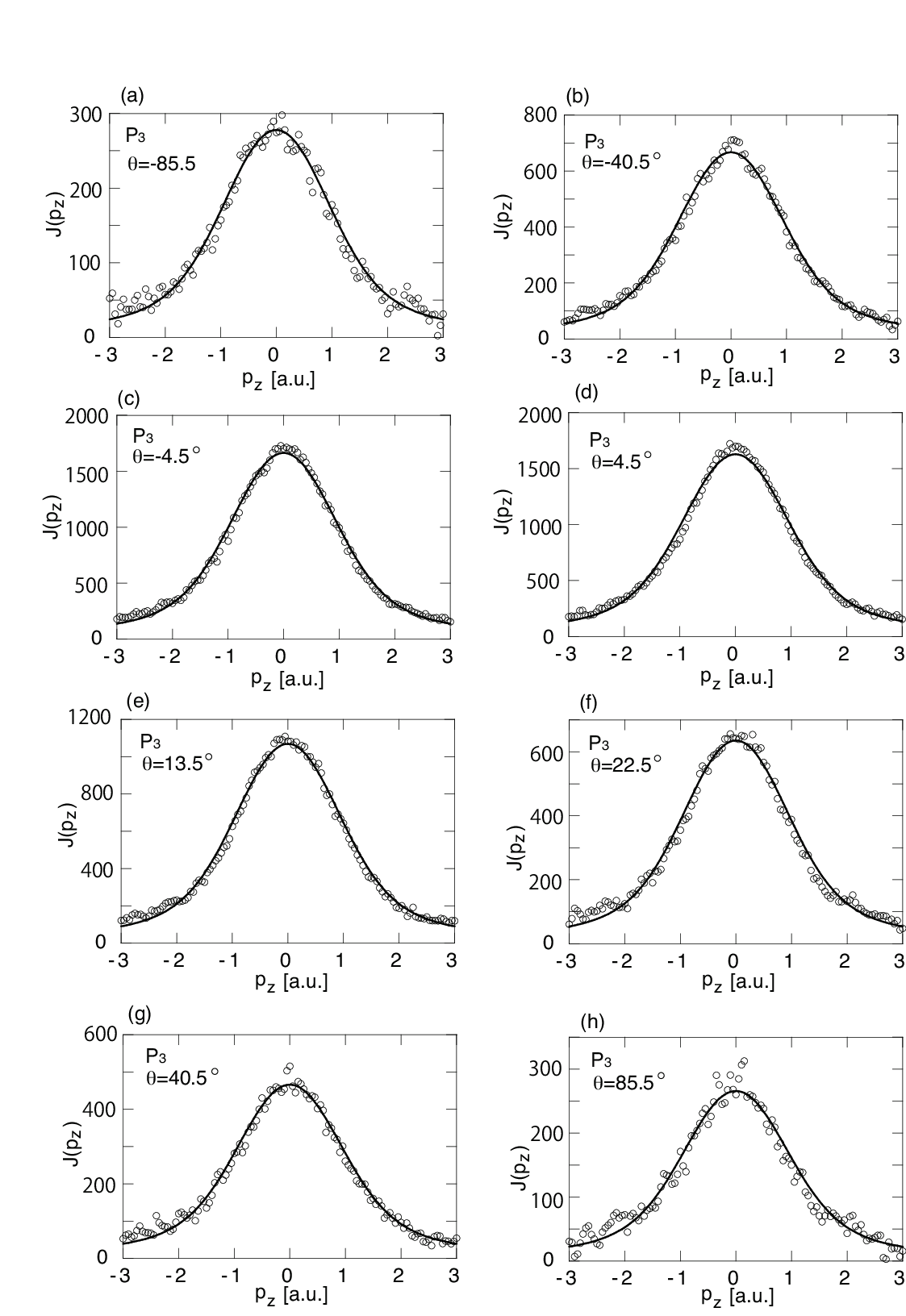}
\caption{{\bf Nonlinear programming fit of Compton profiles at P\boldmath{$_3$}.}
Fits (solid curves) to the experimentally observed Compton profiles (open symbols) for representative crank angles ({\bf a}) $\theta=-85.5^{\circ}$, ({\bf b}) $\theta=-40.5^{\circ}$, ({\bf c}) $\theta=-4.5^{\circ}$, ({\bf d}) $\theta=4.5^{\circ}$, ({\bf e}) $\theta=13.5^{\circ}$, ({\bf f}) $\theta=22.5^{\circ}$, ({\bf g}) $\theta=40.5^{\circ}$, and  ({\bf h}) $\theta=85.5^{\circ}$, obtained using \eq{reaction} with the solution given by \eq{reaction-ans}. 
}
\label{fit-profile}
\end{figure}
%%%%%%%%%%%%%%%%%%%%%%%%%%%%%%%%%%%%%%%%%%%%%%%%%

To mitigate this ill-conditioning and ensure robust extraction of the molecular ratios, we employ a multi-start  optimization strategy. For each crank angle, the nonlinear programming problem is solved 80 times from randomly initialized starting values of $\{r_{j}\}$ and $\alpha$, drawn uniformly from the physically admissible parameter space. We retain the five solutions with the smallest residual $F(\{r_{j}\},\alpha)$. Crucially, the identified ratios must also be  self-consistent across all crank angles during the compression process---a physical constraint that substantially narrows the solution space. This procedure robustly determines the pre-combustion molecular composition [left-hand side of \eq{reaction} of the main text], which in turn uniquely fixes the post-combustion composition [right-hand side of \eq{reaction}]. 
 
\subsection{Results and confidence levels} 
The multi-start optimization yields deviations from stoichiometric coefficients: 
 \be
x_{1} \approx x_{2} \approx  x_{3} \approx x_{4} \leq 0.1
\ee
with confidence levels exceeding 95~\% at positions P$_1$, P$_2$, P$_4$, P$_6$, and P$_7$, and exceeding 85~\% at P$_3$ and P$_5$---the two positions most affected by the asymmetric placement of the glow plug. Since $x_{i} = 0.1$ represents a deviation of less than 5~\% relative to the stoichiometric coefficients in \eq{reaction}, these results constitute strong quantitative evidence for chemically complete combustion. The current accuracy is more than sufficient to support the main conclusions regarding temperature and density distributions, which depend on molecular composition only through the electron-weighted sum $n_{r}$ [see \eq{constant} of the main text].
 
\subsection{Validity of the single step approximation during ignition} 
Clear signatures of ignition delay are observed in Fig.~\ref{dT} of the main text within the interval $4.5^{\circ} \lesssim \theta \lesssim 22.5^{\circ}$. In this transient regime, the single-step reaction of \eq{reaction2} is formally inadequate, and a rigorous treatment would require a detailed kinetic mechanism involving dozens of intermediate species and short-lived radicals (e.g., OH, CH$_{2}$OH, H, O). Direct identification of such radicals via Compton profile analysis would require substantially improved momentum resolution to distinguish them from the dominant closed-shell species. Within the present experimental accuracy, however, the measured Compton profiles during this interval are still acceptably reproduced by the product-side composition of \eq{reaction2}. This indicates that, at the current level of precision, the Compton profiles of the transient radical species are not spectroscopically distinguishable from those of the stable products. Unambiguous radical identification via Compton scattering will require improvement in momentum resolution by at least a factor of two (toward $\Delta p_{z} \sim 0.57$~a.u.) together with increased statistical accuracy.

Representative nonlinear programming fits to the measured Compton profiles at position P$_3$ are shown in Fig.~\ref{fit-profile} for a series of crank angles spanning the full combustion cycle. The quality of Compton profile fitting at P$_{3}$ was worst in the present experiments, yet reasonable good fit is achieved as seen in \fig{fit-profile}. 
During the compression phase [$\theta < 0^{\circ}$; panels (a)--(c)], agreement between fits and experimental data is very good, confirming accurate description of the pre-combustion gas. During the early expansion phase [$\theta = 4.5^{\circ}$,  $13.5^{\circ}$, $22.5^{\circ}$; panels (d)--(f)], fits remain very good within the experimental uncertainties despite expected radical formation, consistent with spectroscopic indistinguishability noted above. At later crank angles [$\theta = 40.5^{\circ}$ and $\theta  = 85.5^{\circ}$; panels (g),(h)], the combustion reaction is complete and the product composition is well described by the right-hand side of \eq{reaction2}, confirming the internal consistency of the analysis.

\section{Assessment of the transient temperature drop at ignition in \fig{P4-temp}}
In the main text, the pre-combustion value $n_{r}=16.919$ was used before ignition, while the final post-combustion value $n_{r}^{'}=15.945$ was applied immediately after ignition. This treatment implicitly assumed an instantaneous change of the molecular composition at ignition. Because \eq{T-after} is directly proportional to $n_{r}^{'}$, such a discontinuous substitution can produce an artificial discontinuity in the reconstructed temperature. 

To consider the evolution of $n_{r}^{'}$ just after ignition, we  used the detailed methanol oxidation mechanism of Burke {\it et al.} \cite{burke16} and performed chemical-kinetics calculations in Cantera. The mechanism was originally provided in CHEMKIN format and was converted to Cantera YAML format. We used this mechanism to calculate the evolving molecular fraction $r_{j}(\theta)$ and subsequently evaluated  the molecular-composition factor $n_{r}^{'}(\theta)=\sum_{j} n_{ej} r_{j}(\theta)$. We ran a zero-dimensional homogeneous chemical-kinetics calculation. The experimentally measured pressure history was used as the prescribed pressure condition, and the molecular fractions obtained from the calculation were used to evaluate $n_{r}^{'}$ at each crank angle. The calculation was started from the pre-ignition state corresponding to $\theta=-4.5^\circ$ at P$_{4}$.  The resulting molecular-composition factor was found to remain essentially constant over the initial combustion interval. 

This result demonstrates that the molecular-composition factor should not be replaced abruptly by its final post-combustion value immediately after ignition. The final value $n_{r}^{'}=15.945$ represents the molecular composition after the combustion process has proceeded substantially and should not be imposed instantaneously at the onset of the measured transient response.

We next recalculated the temperature using the experimentally measured pressure and intensity together with the angle-dependent molecular-composition factor obtained from Cantera.  At the reference position ($\theta=-4.5^\circ$), the measured quantities are $P_0$=1.4661~MPa, $I_0$=5402, $T_0$=684.7~K. At $\theta=+4.5^\circ$, the measured pressure and intensity are $P(+4.5^\circ)$=1.4963~ MPa, and $I(+4.5^\circ)$=5545. Using the continuously evaluated molecular-composition factor in \eq{T-after},  we obtain $T(-4.5^\circ)$=684.7~K and $T(+4.5^\circ)$=680.8~K. The resulting temperature change is therefore
$\Delta T=-3.9$~K. 

For comparison, if the final post-combustion value $n_{r}^{'}=15.945$ is imposed instantaneously after ignition, the same experimental pressure and intensity data yield $T(+4.5^\circ)=641.6$~K, or $\Delta T=-43.1$~K. 

The difference between 3.9~K and 43.1~K demonstrates that the large temperature decrease observed in \fig{P4-temp} arose predominantly from the discontinuous treatment of the molecular-composition factor.

However, the present Cantera calculation should not be interpreted as a direct simulation of the experimentally observed ignition and temperature evolution. In particular, the present calculation does not reproduce the experimentally observed ignition of the bulk gas away from the glow plug. Moreover, the calculation is zero-dimensional (homogeneous) and does not explicitly describe the spatially localized ignition near the glow plug, convection, molecular diffusion, nor the transient gas dynamics in the reciprocating engine. Therefore, the remaining $\sim 4$-K temperature change cannot be uniquely attributed to a microscopic cooling mechanism on the basis of the present calculation alone. A quantitative separation of genuine thermal effects from transport-related effects would require a spatially resolved reacting-flow calculation incorporating the relevant convection, diffusion, compression/expansion, and local ignition processes. Such a calculation is beyond the scope of the present work.

Accordingly, the present calculation does not by itself establish that the experimentally observed approximately 40~K transient temperature decrease is entirely an artifact, nor does it establish that the full 40~K decrease represents genuine gas cooling. Rather, it demonstrates that a substantial part of the apparent temperature change can arise from the treatment of the time-dependent molecular-composition correction in the Compton thermometry in \eq{T-after}. More measurements under different conditions on the glow plug and fuels will allow to separate various effects.

\section{Compton scattering intensity at all positions}
%%%%%%%%%%%%%%%%%%%%% FIG. 11  S3 %%%%%%%%%%%%%%%%%%%%%%%%
\begin{figure}[t]
\centering
\includegraphics[width=0.5\textwidth]{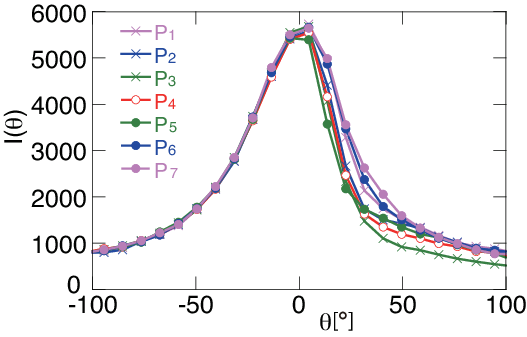}
\caption{{\bf Compton scattering intensity at all positions.}  
Compton scattering intensity $I(\theta)$ as a function of the crank angle $\theta$, measured at all positions P$_1$--P$_7$ inside the combustion chamber. The pronounced post-ignition intensity suppression ($\theta > 0^{\circ}$) reflects the reduced molecular density in the high-temperature combustion region. 
}
\label{intens-all}
\end{figure}
%%%%%%%%%%%%%%%%%%%%%%%%%%%%%%%%%%%%%%%%%%%%%%%%%
Figure~\ref{intens-all} shows the Compton scattering intensity $I(\theta)$ measured at all seven positions as a function of crank angle $\theta$. As expressed in \eq{compton-intensity} of the main text, the intensity is proportional to the electron density within the 1 × 1 × 1~mm$^{3}$ probed volume, which is in turn roughly  proportional to the molecular density $\rho$. For an ideal gas at spatially uniform pressure $P$, the equation of state $P=\rho k_{B}T$  implies $\rho \propto P/T$, so that higher-temperature regions exhibit correspondingly lower gas density and reduced Compton intensity. 

This inverse correlation between temperature and Compton intensity is clearly evident in \fig{intens-all} during the post-ignition expansion phase ($\theta > 0^{\circ}$): the pronounced intensity suppression reflects the rapid reduction in the molecular density accompanying the temperature rise shown in \fig{all-temp} of the main text. The spatial ordering of the intensity curves in this interval mirrors---in inverted form---the spatial ordering of the temperatures, providing a direct visual confirmation of the gas-law relationship used in the temperature analysis. 

By contrast, the temperature inhomogeneities present during compression ($\theta<0^{\circ}$), resolved in the high-sensitivity analysis of \fig{all-temp} of the main text, are not discernible in the raw intensity data of \fig{intens-all}. This is expected: the pre-ignition temperature differences are at most $\sim$ 66~K against a background of $\sim$ 650~K (a relative variation of $\sim$ 10~\%), corresponding to density variations of comparable fractional magnitude that fall below the sensitivity threshold of raw intensity measurements. The quantitative temperature extraction described in Eqs.~(\ref{T-before}) and (\ref{T-after}) in the main text, which exploits both intensity and pressure data simultaneously, provides the necessary sensitivity to resolve these subtle pre-ignition inhomogeneities.

\section{Compton profiles at all other positions}
%%%%%%%%%%%%%%%%%%%%% FIG. 12  S4%%%%%%%%%%%%%%%%%%%%%%%%
\begin{figure}[h]
\centering
\includegraphics[width=0.8\textwidth]{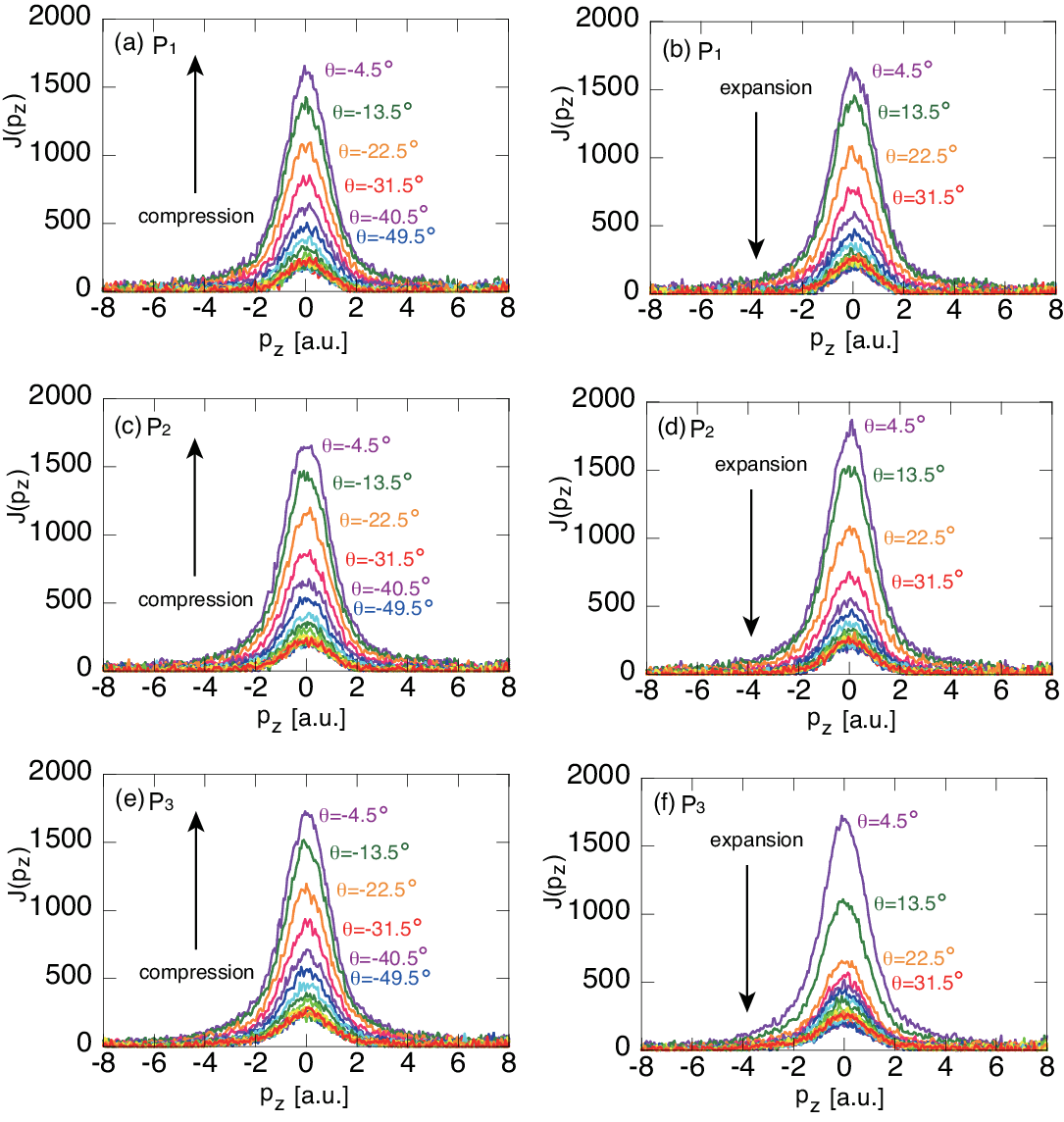}
\caption{{\bf Compton profiles at other positions inside the combustion chamber.} Compton profiles measured at positions away from the chamber center. Panels ({\bf a}) and ({\bf b}) show data acquired at P$_1$ during the compression and expansion processes, respectively; Panels ({\bf c}) and ({\bf d}) correspond to P$_2$, and panels ({\bf e}) and ({\bf f}) to P$_3$. 
}
\label{CP-P1-3}
\end{figure}
%%%%%%%%%%%%%%%%%%%%%%%%%%%%%%%%%%%%%%%%%%%%%%%%%%%%%%%%%%%

\begin{figure}[tb]
\centering
\includegraphics[width=0.8\textwidth]{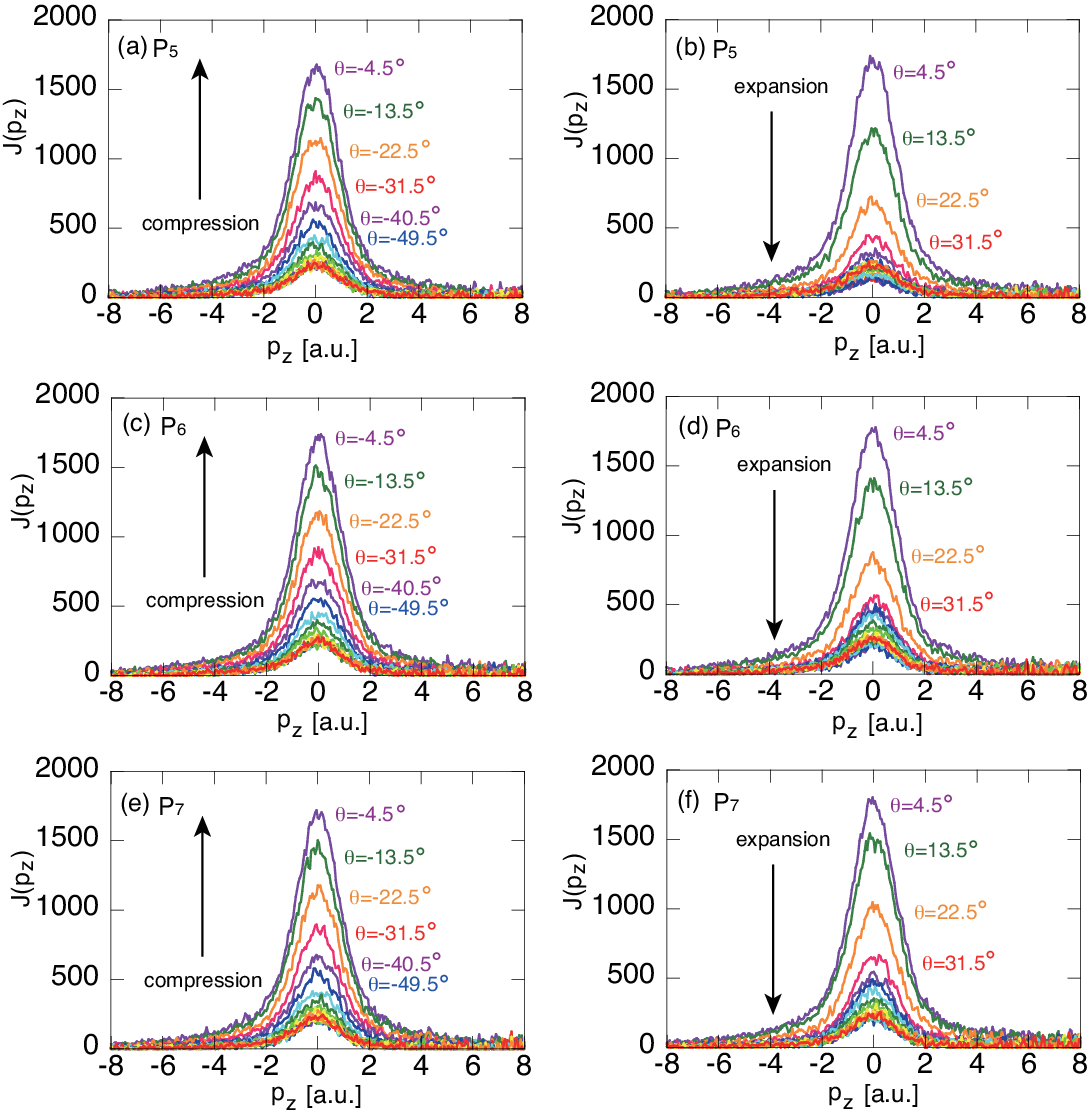}
\caption{{\bf Compton profiles at other positions inside the combustion chamber.} 
Compton profiles measured at additional positions away from the chamber center. Panels ({\bf a}) and ({\bf b}) show data acquired at P$_5$ during the compression and expansion processes, respectively; Panels ({\bf c}) and ({\bf d}) correspond to P$_6$, and panels ({\bf e}) and ({\bf f}) to P$_7$. 
}
\label{CP-P5-7}
\end{figure}

Compton profiles measured at positions P$_1$, P$_2$, and P$_3$, and P$_5$, P$_6$, and P$_7$ are shown in Figs.~\ref{CP-P1-3} and \ref{CP-P5-7}, respectively, for both the compression and expansion processes. These data complement the P$_{4}$ profiles presented in the main text (\fig{CP-P4}) and allow a spatially resolved assessment of the combustion dynamics across the full extent of the chamber. 

During compression ($\theta < 0^{\circ}$), the Compton profiles at all positions exhibit similar shapes and magnitudes, indicating that the molecular density is approximately spatially uniform prior to ignition. A more sensitive analysis, presented in \fig{map-temp}(b) of the main text, reveals a weak but statistically significant spatial inhomogeneity in the molecular density even during compression, reflecting pre-existing temperature gradients within the closed chamber. 

%%%%%%%%%%% FIG. 13 S5%%%%%%%%%%%%%%%%%%%%%%%%
%%%%%%%%%%%%%%%%%%%%%%%%%%%%%%%%%%%%%%%%%%%%%%%%%

In marked contrast, pronounced spatial variations develop during the post-ignition expansion phase ($\theta > 0^{\circ}$). Most conspicuously, the Compton profiles at $\theta=13.5^{\circ}$, $22.5^{\circ}$, and $31.5^{\circ}$ display a strong suppression in overall intensity at positions close to P$_4$, most clearly visible by comparison with the peripheral positions P$_{1}$, P$_{2}$, P$_{6}$, and P$_{7}$. This intensity suppression is a direct consequence of the local reduction in the molecular density driven by thermal expansion in the high-temperature combustion zone centered near the glow plug. The spatial gradient in Compton profile intensity across the chamber at these crank angles therefore constitutes direct, spatially resolved experimental evidence for the molecular density depletion and thermal expansion that accompany the most intense combustion, and is fully consistent with the temperature and molecular density distributions analyzed quantitatively in Figs.~\ref{map-temp} and \ref{all-temp} of the main text.

\end{document}